\documentclass[aps,groupedaddress,superscriptaddress,prd, twocolumn, nofootinbib]{revtex4}
\usepackage{hyperref}
\usepackage{amsmath,amssymb,amsbsy,amsfonts}
\usepackage{graphicx}
\usepackage{epstopdf}
\usepackage{bm}
\usepackage{soul}
\usepackage{array}
\usepackage{latexsym}
\usepackage{multirow}
\usepackage{sansmath}
\usepackage{subcaption}
\usepackage{lipsum}
\usepackage{float}
\usepackage{xcolor}
\usepackage{comment}
\usepackage{csquotes}	
\usepackage[plain]{algorithm}
\usepackage{algpseudocode}

\renewcommand{\theequation}{\arabic{section}.\arabic{equation}}

\def\be{\begin{equation}}
\def\ee{\end{equation}}
\def\bea {\begin{eqnarray}}
\def\eea {\end{eqnarray}}

\makeatletter
\newcommand\makebig[2]{%
  \@xp\newcommand\@xp*\csname#1\endcsname{\bBigg@{#2}}%
  \@xp\newcommand\@xp*\csname#1l\endcsname{\@xp\mathopen\csname#1\endcsname}%
  \@xp\newcommand\@xp*\csname#1r\endcsname{\@xp\mathclose\csname#1\endcsname}%
}
\makeatother
\makebig{biggg} {3.0}
\makebig{Biggg} {3.5}
\makebig{bigggg}{4.0}
\makebig{Bigggg}{4.5}

\begin{document}

\title{Ising spins on a Euclidean wormhole}

\author{Samreen Zaman} \email{szaman@iba.edu.pk}
\affiliation{Department of Mathematical Sciences, IBA, Karachi, Pakistan}

\author{Mustafa Saeed} \email{mustafa.saeed@centre.edu}
\affiliation{Centre College,
Danville, KY, USA 40422}

\author{Babar Qureshi} \email{bqureshi@iba.edu.pk}
\affiliation{Department of Mathematical Sciences, IBA, Karachi, Pakistan}

\begin{abstract}
\vskip 0.2cm

Wormholes attract interest due to their potential for providing shortcuts between causally disconnected spacetime regions; their conjectured mediation of entanglement; the likelihood that they  have observable signatures; their holographic relationship with condensed matter systems; and the utility of Euclidean wormholes in quantum gravity. Within this general context, our motivation is to study how a Euclidean wormhole affects quantum matter and  connects quantum matter degrees of freedom. We do so by constructing an Ising-like model on a Euclidean wormhole geometry and studying how varying the wormhole's size---characterized by its throat radius $b$---affects the model and the correlation between a pair of spins that are equidistant from the wormhole's center. We find that increasing $b$ causes the Ising-like model to undergo a second-order phase transition from disorder to order and strengthens the correlation between the aforementioned spin pairs;  that nearby spins require a larger wormhole to be strongly correlated; and that what causes these behaviors is Euclidean gravity. Therefore, our study adds to existing literature on the gravitational influence of Euclidean wormholes on quantum matter and motivates reconsidering the role of temperature in causing phase transitions and correlations.

\end{abstract}
\maketitle
\setlength{\arrayrulewidth}{0.1mm}
\renewcommand{\arraystretch}{2}
\renewcommand{\theequation}{\arabic{equation}}

\hspace{\parindent}


\section{Introduction}

    Wormholes---aka Einstein-Rosen (ER) bridges---have attracted science-fiction and academic interests alike for decades. One source of interest is that a wormhole may provide a shortcut between causally disconnected spacetime regions.
    Accordingly, studies have investigated the causal
structure of wormholes \cite{f62}, the conditions
for their traversability \cite{mty88, slc21},
and their potential suitability for human travel
\cite{mm21}.
    
    Another source of interest is the  conjecture that a quantum wormhole mediates entanglement between an Einstein-Podolsky-Rosen (EPR) pair. Called  ER = EPR, this conjecture was originally proposed in the context of entangled black holes \cite{ms13} and has since then  been extended, for example to quarks \cite{jkk131, jkk132}. Notably, studies have modeled  and suggested experiments  to test ER = EPR; see \cite{k23} and  \cite{ie26} respectively. 

    Further, it is possible that wormholes have observable imprints. For example, \cite{st19} showed that matter's influence across a  traversable wormhole has astrophysical consequences; see also \cite{krascom, stdereply} for comments on \cite{st19}. Independently, \cite{dvg22} showed that  the spectra of polarized light from traversable wormholes is nearly identical to that from black holes. 

    Wormhole physics could also be  probed indirectly via condensed matter systems. Notably, eternal traversable wormholes are holographically dual to a phase of matter exhibited by coupled Sachdev-Ye-Kitaev (SYK) models \cite{malqi18},  which represent real, interacting  Majorana fermions. Motivated by experimental realization, \cite{malqi18} has been generalized  to  complex  fermions \cite{Sahoo20, garcia21}. Additionally, \cite{garcia212} showed that two uncoupled SYK models  exhibit a phase corresponding to a Euclidean wormhole in Jackiw–Teitelboim (JT) gravity,  a toy model to study quantum gravity (QG).

    Euclidean wormholes are  important in QG for other reasons too; see \cite{c23, n25} for a review. For example, due to a Euclidean wormhole's influence on black hole evaporation \cite{h88} and the cosmological constant \cite{c88}, Euclidean QG studies have explored the types of matter that can source such a geometry \cite{hp90, rci24}.  Euclidean wormholes are also studied in  AdS-CFT \cite{mm04} and string theory \cite{nima07}. 
    
    Within these  contexts, our motivation is to study how a Euclidean wormhole affects quantum matter and connects quantum matter degrees of freedom. Our method follows the one  in \cite{SaeHus24, sbmx} which built  Ising-like models on Euclidean backgrounds, such as Schwarzschild, extremal Reissner--Nordstr\"{o}m and AdS black holes; showed that the spins become ordered via a second order phase transition in response to a decrease in the geometry's curvature; and explained why these results are coordinate-independent. 
    
    Accordingly, we construct an Ising-like model on a Euclidean wormhole geometry to see how varying the curvature---which is inversely related to the  wormhole throat's radius, $b$---affects spin alignment and correlations. Following \cite{SaeHus24, sbmx}, we start  with the action of a scalar field on a Euclidean wormhole geometry,  discretize the geometry to obtain a lattice, restrict the field to take spin values, and quantize the field via the path integral. This yields the Ising-like model  in which spin  behavior depends on the wormhole geometry---specifically, the spin interactions are inhomogeneous and depend on $b$---and the path integral plays the role of the partition function.   

    Our main result is that a large Euclidean wormhole, by virtue of its gravity alone, orders and strongly correlates the Ising spins. Specifically, we show that increasing $b$ (which decreases curvature) causes the Ising-like model to undergo a second order phase transition from disorder to order at a sub-Planckian critical $b$. Additionally, we show that increasing $b$  correlates a pair of spins that are equidistant from the wormhole's center and that a  nearby spin pair requires a larger wormhole to be strongly correlated. We also demonstrate that what causes these behaviors is Euclidean gravity. Due to our method and results, our study adds to the existing literature on wormhole physics, in general, and the gravitational influence of Euclidean wormholes on quantum matter, in particular. Additionally, our study---with \cite{sbmx}---provides motivation to reconsider the role of temperature in causing phase transitions and correlations. 
    
    The rest of this manuscript is organized as follows. Section II reviews the Lorentzian and Euclidean wormhole geometries. Section III discusses our approach of constructing an Ising-like model on a Euclidean wormhole geometry. Section IV provides details regarding the numerical simulations and presents our results. Finally, section V summarizes our work, reflects on it and offers directions for future extensions.  We use Planck units and $k_B=1$.

\section{Euclidean wormhole}

\hspace{\parindent}

This section reviews the relevant geometric and curvature
properties of the Lorentzian wormhole spacetime and its Euclideanization.
We use the Kretschmann scalar to characterize curvature since
it provides a coordinate-independent measure of the gravitational strength and helps to identify possible singularities.
After presenting the Lorentzian geometry and its curvature, we
perform a Wick rotation to obtain the corresponding Euclidean
metric.

We consider the Lorentzian wormhole geometry  described by the metric
\begin{equation}
ds^{2} = -dt^{2} + dr^{2} + (b^{2} + r^{2})\,(d\theta^{2} +
\sin^{2}(\theta)\, d\phi^{2}),
\label{eq:lorentzian_wormhole}
\end{equation}
where $t \in (-\infty,\infty)$, $r \in (-\infty,\infty)$,
$(\theta,\phi)$ are the angular coordinates on the
two-sphere, and $b$ is a positive constant \cite{h21}. The geometry is symmetric under $r\to -r$ and becomes flat as $|r|\to\infty$. When $r=0$, the areal radius 
\begin{align}
    \rho=\sqrt{b^{2} + r^{2}}
\end{align}
attains its minimum value of $b$. Therefore, $b$ is the radius of the wormhole's throat that connects the two
identical asymptotically flat regions. It is the characteristic length scale for this geometry. The metric in \eqref{eq:lorentzian_wormhole} is non-singular, as  confirmed by its curvature scalars, such as the Kretschmann curvature scalar:
\begin{equation}
\begin{split}
K(r)=&\,R_{abcd}R^{abcd}\\
=&\,\frac{12\,b^{4}}{(b^{2}+r^{2})^{4}}.
\label{eq:kretschmann}
\end{split}
\end{equation}

Since $b$ is a natural scale for the geometry, we define another radial coordinate relative to it:
\begin{align}
\label{eq:urb}
    u=\frac{r}{b}.
\end{align}
Fixing $u$ sets the distance relative to $b$, the natural length scale for the geometry. For example, fixing $u=1$ fixes the location at $r=b$, enabling one to---for example---study how $K$ changes by varying $b$ at that location. This is useful because we will---as described later---study how spins at fixed locations (like $r=b$) respond only to a change in the Euclidean wormhole's gravitational influence. 

\begin{figure}
\centering
\includegraphics[width=0.7\columnwidth]{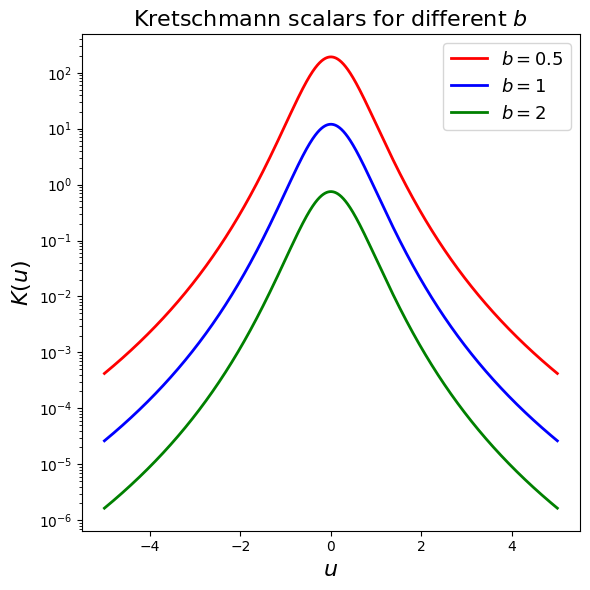}
\caption{\label{fig:figure1}
Kretschmann scalar $K$ vs. $u$ for different throat radii
$b$, with $K$ being shown on the log scale. 
The curvature is maximal at the throat $u=0$, and decreases with increasing $|u|$.
At fixed $u$, increasing $b$ decreases the curvature, indicating weaker
gravitational strength. 
}
\label{fig:Kretschmann}
\end{figure}

In terms of $u$, the Kretschmann scalar becomes 
\begin{align}
    K=\frac{12}{b^4 \,(1+u^2)^4}.
\end{align}
As  shown in figure \ref{fig:figure1}, the curvature weakens with increasing
$|u|$ and  $b$.
For what follows, we will revert back to $r$ and re-introduce $u$ when we discuss the Ising-like model on the Euclidean wormhole.

To obtain the corresponding Euclidean geometry, we Wick
rotate
\begin{equation}
t\rightarrow -i\tau;
\label{eq:wick_rotation}
\end{equation}
this gives the Euclidean wormhole metric
\begin{equation}
ds^{2}=d\tau^{2}+dr^{2}+(b^{2}+r^{2})\,(d\theta^{2}+\sin^{2}\theta\,
d\phi^{2}).
\label{eq:euclidean_wormhole}
\end{equation}
This geometry is free from conical singularities.
Therefore, we do not need to make Euclidean time coordinate $\tau$ periodic. 

To summarize, this section reviews the Lorentzian and Euclidean wormhole geometries, introduces a $ b-$dependent coordinate $u$ and shows that the  wormhole's curvature, as quantified by its Kretschmann scalar, weakens as  $b$ and  $|u
|$ increase. 

\section{Ising-like model on a Euclidean wormhole}

In this section, we construct an Ising-like model on a Euclidean wormhole.
The procedure involves discretizing the Euclidean action of a
scalar field on a curved geometry, restricting the field to take spin values and quantizing via the path integral approach. Through this procedure, one obtains a statistical spin system in which the spin couplings are determined by the background geometry and the path integral serves as the partition function. Our formalism is Euclidean quantum field theory on curved background (QFTCB).

We start with the Euclidean action of a massless scalar field on a curved  background:
\begin{equation}
I_{E}[\Phi]
= \frac{1}{2}
\int d^{4}x\,\sqrt{g}\,g^{ab}\,\partial_{a}\Phi\,\partial_{b}\Phi;
\label{eq:scalar_action_general}
\end{equation}
here $g_{ab}$ is the Euclidean metric and $g=\det g_{ab}$ is the metric's determinant.
In the equation above, we substitute the Euclidean wormhole geometry \eqref{eq:euclidean_wormhole} and restrict the field
to depend only on $\tau$ and $r$, i.e.\
$\Phi\equiv\Phi(\tau,r)$.
Consequently, integrating over the angular coordinates yields the action
\begin{widetext}
\begin{equation}
I_{E}[\Phi]
= 2\pi
\int_{0}^{\beta}d\tau
\int_{-R}^{R}d r\,
(b^{2}+r^2)
\left[
\left(\frac{\partial\Phi}{\partial\tau}\right)^{2}
+ \left(\frac{\partial\Phi}{\partial r}\right)^{2}
\right].
\label{eq:scalar_action_reduced}
\end{equation}
\end{widetext}
Here, 
the factor $(b^{2}+r^{2})$ comes from $\sqrt{g}$ and it introduces spatial inhomogeneities in the spin model. Further, $\beta$ and $R$ are the time and radial extents of the background geometry that are introduced to ensure a finite background. Since the wormhole throat size $b$ is a natural length scale for the geometry, we  express $R$---but not $\beta$---as a multiple of it: specifically, we select $R=cb$ with $c>0$.

We discretize the $(\tau,r)$
plane into an $N\times N$ lattice with discretizations
\begin{equation}
\epsilon_{\tau}=\frac{\beta}{N},
\qquad
\epsilon_{r}=\frac{2R}{N},
\label{eq:lattice_spacings}
\end{equation}
and coordinates
\begin{equation}
\tau_{m}=m\,\epsilon_{\tau},
\quad
r_{n}=-R+n\,\epsilon_{r},
\quad m,n=1,\ldots,N.
\label{eq:lattice_coordinates}
\end{equation}
This prescription fixes a lattice site's radial position relative to the wormhole. For example, a lattice site located at $r=b$ remains at $r=b$ regardless of $b$. Therefore, this choice of discretization enables us to study how matter  at fixed locations (like $r = b$)
responds only to a change in geometry. We also replace derivatives by finite differences:
\begin{equation}
\begin{split}
\partial_{\tau}\Phi
\rightarrow&\, \frac{\Phi_{m+1,n}-\Phi_{m,n}}{\epsilon_{\tau}},\\
\partial_{r}\Phi
\rightarrow&\, \frac{\Phi_{m,n+1}-\Phi_{m,n}}{\epsilon_{r}}.
\label{eq:finite_differences}
\end{split}
\end{equation}

These replacements yield the discretized version of
~\eqref{eq:scalar_action_reduced}:
\begin{widetext}
\begin{equation}
\begin{split}
I_{E}[\Phi]
= &\,4\pi \sum_{m,n=1}^{N} \Bigg\{
-\Phi_{m,n}(b^{2}+r_{n}^{2})
\left[
\frac{2\,c\,b}{\beta}\,\Phi_{m+1,n}
+\frac{\beta}{2\,c\,b}\,\Phi_{m,n+1}
\right]\\
&\,+\Phi_{m,n}^{2}
\left[
\frac{2\,c\,b}{\beta}\,(b^{2}+r_{n}^{2})
+\frac{\beta}{4\,c\,b}
\Big((b^{2}+r_{n-1}^{2})+(b^{2}+r_{n}^{2})\Big)
\right]
\Bigg\}.
\label{eq:discrete_action_full}
\end{split}
\end{equation}
\end{widetext}
The first line of ~\eqref{eq:discrete_action_full} corresponds
to nearest-neighbor interactions in the $\tau$ and $r$ directions,
while the second line represents local self-interaction terms. Lastly, to obtain the Ising-like model, we restrict the field values to the
discrete set
\begin{equation}
\Phi_{m,n}\in \{-1,1\}.
\label{eq:ising_values}
\end{equation}
Since $\Phi_{m,n}^2=1$ at every site, the self-interaction term is independent of spin value and does not affect average values.  In terms of $u$, the Ising-like model is described by the action
\begin{widetext}
\begin{equation}
\begin{split}
I_{E}[\Phi]
= &\,4\pi \sum_{m,n=1}^{N} \Bigg\{
-\Phi_{m,n}\,b^2\,(1+u_{n}^{2})
\left[
\frac{2\,c\,b}{\beta}\,\Phi_{m+1,n}
+\frac{\beta}{2\,c\,b}\,\Phi_{m,n+1}
\right]\\
&\,+\Phi_{m,n}^{2}
\left[
\frac{2\,c\,b^3}{\beta}\,(1+u_{n}^{2})
+\frac{b\,\beta}{4\,c}
\Big((1+u_{n-1}^{2})+(1+u_{n}^{2})\Big)
\right]
\Bigg\}.
\label{eq:discrete_action_u}
\end{split}
\end{equation}
\end{widetext}

This Ising-like model has position-dependent couplings
determined by the factor $(1+u_n^2)$.
Therefore, geometric inhomogeneity of the wormhole  translates into inhomogeneous spin interactions. Notably, for a fixed $b$, increasing $|u|$ weakens curvature (see figure \ref{fig:figure1}) and strengthens the interactions.  Therefore, for a fixed $b$ one can expect disorder closer to the center, where Euclidean gravity is stronger.  Additionally, the interactions depend on $b$. Specifically, the vertical and horizontal interactions are proportional to $b^3$ and $b$ respectively. Therefore, for a fixed $u$, increasing $b$  weakens the  curvature and strengthens spin couplings. This suggests that the spin model will transition from a disordered phase to an ordered one as $b$ increases and curvature weakens.

The change in the system's behavior can be studied further via  expectation values. We propose to compute these via the Euclidean path integral 
\begin{equation}
\mathcal{Z}=\int\mathcal{D}\Phi\,e^{-I_{E}[\Phi]},
\label{eq:partition_function}
\end{equation}
a choice which makes  the Ising spins quantum and the relevant formalism  Euclidean QFTCB. Additionally, we note that the path integral  resembles a statistical mechanics partition function.

To summarize, in this section we construct an Ising-like model on a Euclidean wormhole background and discuss features of the model, such as inhomogeneous spin interactions that strengthen as curvature weakens. Quantizing the Ising spins via the path integral approach enables us to study the system's behavior further via expectation values and puts the analysis in the realm of Euclidean QFTCB.

\section{Numerical simulations and results}

In this section, we will  explore how spin behavior changes in response to variations in $b$ via expectation values. To compute these, we require probabilities which, in turn, require the partition function in \eqref{eq:partition_function}. However, computing $\mathcal{Z}$   is challenging whereby we use  the Markov chain Monte Carlo (MC) to generate probabilistic spin configurations. We also  outline the choices made in performing the MC simulations and clarify if the qualitative results change if different choices are made.

We use periodic boundary conditions (PBC) in the $\tau$ and $r$ directions for simplicity and also to limit finite-size effects. Due to this choice, spins at the opposite ends of the temporal and radial coordinates interact. To quantify the impact of boundary effects on the overall behavior, we use the ratio of spins on the boundary  to total spins: 
\begin{align}
    \zeta=\frac{4N}{N^2}.
\end{align}
Since  $\zeta\sim N^{-1}$, we use $N=80$.

PBC in $\tau$ endows the geometry with a temperature, 
\begin{align}
    T=\beta^{-1}.
\end{align} 
Since the wormhole geometry does not have a characteristic time scale, we select $\beta=1$. Accordingly, the Euclidean wormhole geometries we consider are at Planck temperature regardless of $b$. 

Recall that $r\in[-R,R]$ where  $R=c\,b$ and $b$ is the geometry's characteristic length scale. To meaningfully probe the Euclidean wormhole's gravitational influence, we select $c=5$ so that $R$ is within an order of magnitude of $b$. Note that  if $c$ is large  then one effectively has two identical regions of flat space, which we avoid.

For the simulation, we fix $b$, which in turn fixes  $\epsilon_r$; see \eqref{eq:lattice_spacings}. We initialize with a perfectly aligned lattice and generate subsequent configurations  via a Markov chain MC. Here, a single MC step comprises randomly selecting a spin, flipping its value, computing $\Delta I$, and accepting the spin flip provided 
\begin{align}
    \exp(-\Delta I)\geq \text{rand}[0,1].
\end{align}

We define a MC sweep as $N^2$ MC steps. After each MC sweep, $I_E$ is computed and the process is repeated until the graph of $I_E$ vs. sweeps thermalizes i.e it resembles thermal fluctuations about an average value.  

After thermalization we perform an additional $N_M=2000$ measurement sweeps. After each measurement sweep, we compute observables of interest, which we will collectively call $\mathcal{O}$. These observables include  alignment:
\begin{align}
    A=\Bigg|\sum_{m,n=1}^N \Phi_{m,n}\Bigg|,
\end{align}
which measures overall order, and the disconnected correlator:
\begin{align}
    C_{ij}
    = \Phi_{\bar{m},\,i}\,\Phi_{\bar{m},\,j},
\end{align}
a measure of spin correlation, partly due to the overall order. In the equation above, $\bar{m}$ denotes a fixed row. Since spin interactions are independent of $m$, different $\bar{m}$ are expected to lead to similar physical results.  For what follows, we fix $\bar{m}=1$. 

After $N_M$ sweeps we compute average values via
\begin{align}
    \langle\mathcal{O}\rangle=\frac{1}{N_M}\sum_{k=1}^{N_M}\mathcal{O}_k.
\end{align}
To see if the Ising-like model undergoes a phase transition as $b$ is varied, we use average alignment per spin 
\begin{align}
     \mathcal{A}=\displaystyle{\frac{\langle A \rangle}{N^2}}
\end{align}
 and magnetic susceptibility per spin
\begin{align}
    \chi=\left(\frac{1}{N^2}\right)\left(\frac{1}{T}\right)\left(\langle A^2\rangle - \langle A \rangle ^2 \right).
\end{align}
Our prescription for studying correlations uses
\begin{align}
    \mathcal{C}_{ij}=\big|\langle C_{ij}\rangle\big|.
\end{align}
Recall that the spins  are quantum whereby  $\mathcal{C}_{ij}$ is a  quantum correlator.

We study $\mathcal{C}_{ij}$ for  spin pairs in which each spin is equidistant from the wormhole's center. There are three distinct cases for a spin's location in such a pair:  $|r_n|<b$, $|r_n|=b$ and $|r_n|>b$, or alternatively $|u_n|<1$, $|u_n|=1$ and $|u_n|>1$. For what follows, we will use $u$. We demonstrate how $\mathcal{C}_{ij}$  varies with $b$ for each distinct case. A concise representation for the spin location  is  
\begin{align}
\label{eq:spinsep}
    |u_n|=\bar{c}
\end{align}
where we select 
\begin{align}
    \bar{c}=\displaystyle{\frac{1}{2}, 1\,\,\text{and}\,2}
\end{align}
 to represent the three distinct cases. The corresponding lattice sites are
\begin{align}
    n_{\pm}=\frac{N}{2}\left(1\pm\frac{\bar{c}}{c}\,\right)
\end{align}
and they correspond to $u_n>0$ and $u_n<0$ respectively. Hereon, we will denote the correlator as $\mathcal{C}$ instead of $\mathcal{C}_{ij}$ and specify spin separation by $\bar{c}$.

\begin{figure*}[htbp!]
\centering
\includegraphics[width=\textwidth]{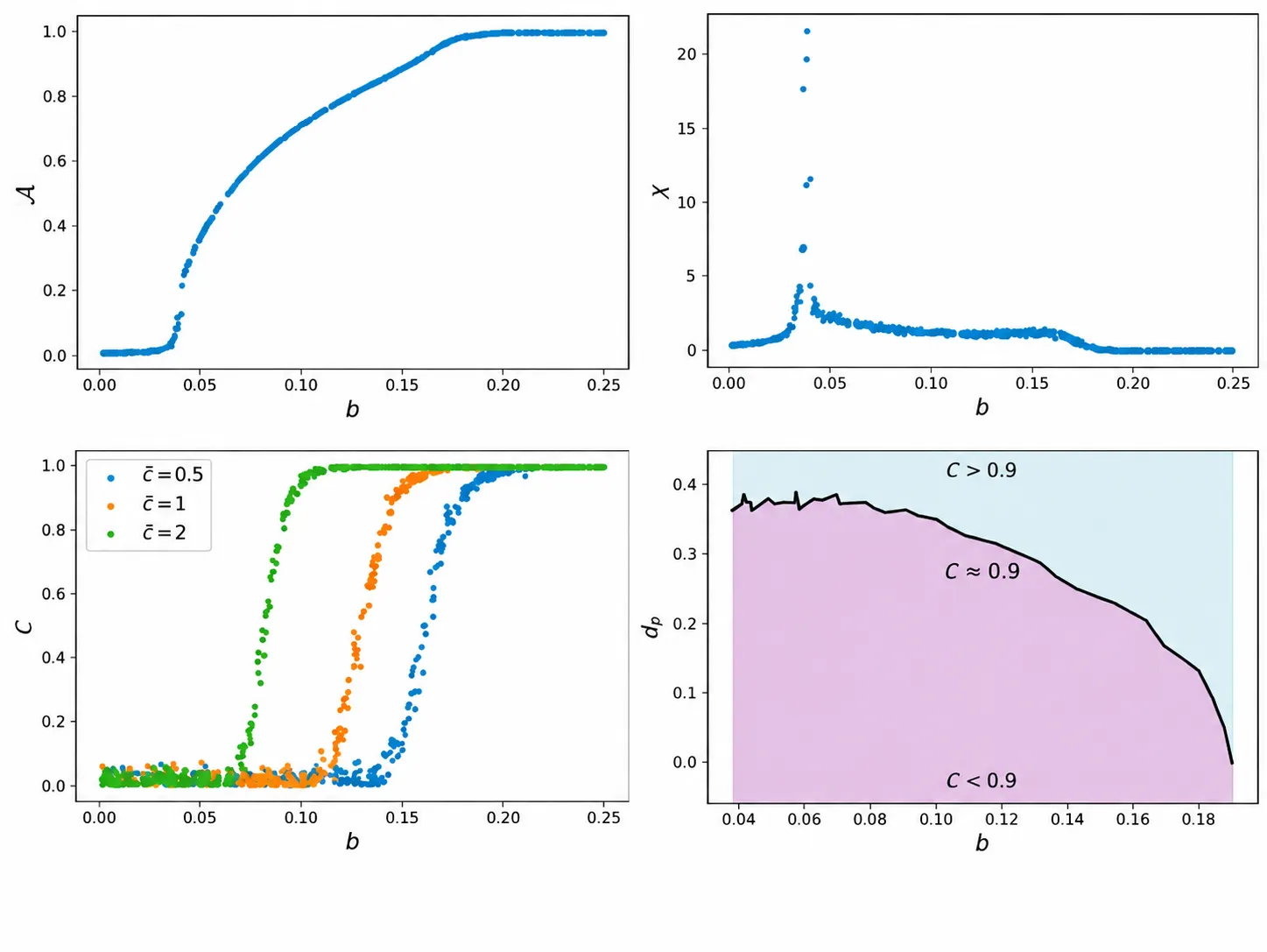}
\caption{\label{fig:figure2} Results for alignment,  magnetic susceptibility, select correlators and physical distances for high correlations vs. $b$. In the latter, the solid black line represents $\mathcal{C}\approx0.9.$
}
\end{figure*}

Our results are in figure \ref{fig:figure2}.
In the top row, the alignment graph shows that the model smoothly transitions from a disordered phase to an ordered phase as $b$ increases. This is a second-order phase transition that occurs as the  Euclidean gravity that the system experiences decreases. The transition occurs at $b=0.038$ as indicated by the peak of the susceptibility graph. Notably, the critical throat radius is sub-Planckian.

The left graph in the bottom row shows a general trend that spin correlations strengthen with increasing $b$. The graph also shows that out of the three pairs, the one satisfying   $|u_n|<1$ requires the largest wormhole to be perfectly correlated. This can be explained in terms of Euclidean gravitational strength and spin couplings. For small $|u|$, the curvature is strong and the couplings are weak, causing low correlations. Consequently, increasing $b$ lowers curvature and  strengthens couplings and  correlations. In contrast, for large $u$, the curvature is weaker and the spin couplings are stronger. Therefore, a large $b$ is not required for high correlations.

Notably, the spin  separation for $\mathcal{C}$ is $b$-dependent; see \eqref{eq:urb} and \eqref{eq:spinsep}. For this reason, we also  determine the physical distance $d_p$ across which a wormhole causes spins to be ``strongly'' correlated. We define  ``strong'' correlations as those satisfying  $\mathcal{C}\geq 0.9$. Accordingly, we compute $\mathcal{C}$ for all relevant spin pairs, note $b$ when $\mathcal{C}\approx0.9$, and substitute this $b$ and spin sites $n_{\pm}$ in \eqref{eq:lattice_coordinates} to find $d_p$. The right graph in the bottom row demonstrates the relationship between $d_p$ and $b$, showing that nearby spins require a larger wormhole to be strongly correlated.

To summarize, in this section we review the MC procedure we used to study the effects of varying the wormhole's throat radius $b$ on the Ising spins. We probe overall spin behavior in addition to correlation between a spin pair in which each spin is equidistant from the wormhole's center. The corresponding observables are average alignment $\mathcal{A}$ and the disconnected correlator $\mathcal{C}$ respectively. We find that increasing $b$---which weakens curvature and strengthens spin couplings---orders the spins via a second-order phase transition at sub-Planckian $b$ and strengthens the correlations between the spin pairs. We also show that a nearby spin pair requires a larger wormhole to be strongly correlated. 

These qualitative results are unchanged if we relax the PBC in both time and space\footnote{Relaxing PBC in Euclidean time renders inapplicable the notion of the background's temperature.}; choose a different limit for the radial coordinate provided $c$ is near or less than ten \footnote{For $c=1$, the critical $b$ is larger but still sub-Planckian. This may be inferred from our result that a larger wormhole is required to strongly correlate nearby spins. For large $c$, the transition is absent since one is effectively probing flat space.}; use a larger lattice by increasing $N$; or use a different row  $\bar{m}$ to compute the correlator $\mathcal{C}$.

\section{Reflections}
Our work studies the gravitational influence of a Euclidean wormhole on quantum matter using a new method. Specifically, we construct an Ising-like model on a Euclidean wormhole geometry and probe how varying the throat's radius $b$ affects spin behavior. We demonstrate that increasing $b$ orders the spins via a second order phase transition that occurs at sub-Planckian $b$;  increasing $b$ strengthens the correlations between  spins on opposite sides of the wormhole; and that nearby spins  require a larger wormhole to be strongly correlated. 

We demonstrate that the mechanism causing these features is not temperature. Recall that the background's temperature is 1 regardless of $b$. Rather, it is the wormhole's geometry---which depends on $b$---which is responsible. We show how increasing $b$ weakens curvature at a fixed lattice site,  strengthens spin couplings, and leads to order and strong correlations. For this reason, our work---along with \cite{sbmx}---motivates reconsidering the role of temperature in causing phase transitions and correlations.

Our results also add to the existing literature on a wormhole's gravitational influence on matter with little overlap. For example, our result regarding  correlations between spins that are equidistant from the wormhole's center shows---in the spirit of \cite{st19}---that matter can exert influence across a wormhole. 

Our finding that a wormhole correlates spins is distinct from ER = EPR for three reasons. Firstly, correlation is not entanglement. Secondly, the wormholes we use are classical and Euclidean, unlike the quantum, Lorentzian wormholes proposed in ER = EPR. Thirdly, ER = EPR conjectures that  a wormhole geometry and entanglement are linked, with entanglement possibly causing the wormhole. We, on the other hand, investigate how a fixed Euclidean wormhole correlates spins. Recall  that our formalism is Euclidean QFTCB in which the geometry is unaffected by the quantum matter.

We note that Ising-like models on Euclidean black holes exhibit similar phase transitions at sub-Planckian mass $M$, with $M$ being the relevant metric parameter \cite{SaeHus24, sbmx}. Regardless of this similarity, the   inhomogeneous spin interactions  are different on  black hole and wormhole backgrounds. This is because the spin interactions  depend on the background. Given this, and in the context of studies that show black holes and wormholes have similar imprints  \cite{dvg22}, it will be useful to explore spin behaviors  that distinguish a Euclidean black hole from a wormhole. 

There are several other avenues for future explorations. One may consider wormholes that are asymptotically AdS, due to their importance to the AdS-CFT correspondence \cite{mm04}. Independently, one may explore the effect of higher spin, or not restricting field values.

{\bf Acknowledgements} MS is supported by the FDC award at Centre College. We thank Irfan Javed and Hassan Mehmood for helpful comments on the manuscript.

\bibliography{ref}

\end{document}